\documentclass[aip,reprint,12pt,onecolumn,a4paper,longbibliography,groupedaddress,tightenlines,floatfix]{revtex4-2}

\usepackage{graphicx}
\usepackage{rotating}
\usepackage{microtype}
\usepackage{amsmath, amssymb}
\AtBeginDocument{\usepackage{booktabs}}

\usepackage[T1]{fontenc}

\usepackage{mlmodern}

\usepackage[siunitx,american]{circuitikz}
\usetikzlibrary{calc,arrows.meta}

\renewcommand{\figurename}{Figure}

\usepackage{xcolor}
\definecolor{linkblue}{RGB}{0,90,100}
\usepackage[colorlinks=true, citecolor=linkblue, urlcolor=linkblue, linkcolor=black]{hyperref}
\hypersetup{pdftitle={Optimal sampling temperature for posterior estimation in a polymer probabilistic computer}}
\usepackage{cleveref}\crefname{equation}{Eq.}{Eqs.}

\DeclareMathOperator{\pr}{\mathrm{Pr}}

\DeclareMathOperator{\var}{\mathrm{Var}}

\DeclareMathOperator{\tr}{\mathrm{tr}}

\newcommand{\kl}[2]{D_{\mathrm{KL}}\mathopen{}\left(#1 \,\|\,  #2\right)\mathclose{}}
\newcommand{\aver}[2][]{\mathopen{}\left\langle#2\right\rangle_{#1}\mathclose{}}

\begin{document}

\title{Optimal sampling temperature for posterior estimation in a polymer probabilistic computer}

\author{Travis Wanless}
\affiliation{Center for Optical Materials Science and Engineering Technologies (COMSET), Clemson University, Clemson, SC 29634, USA}
\affiliation{Department of Materials Science and Engineering, Clemson University, Clemson, SC 29634, USA}

\author{Yuriy Bandera}
\affiliation{Center for Optical Materials Science and Engineering Technologies (COMSET), Clemson University, Clemson, SC 29634, USA}
\affiliation{Department of Materials Science and Engineering, Clemson University, Clemson, SC 29634, USA}

\author{Stephen H. Foulger}
\email[Corresponding author: ]{foulger@clemson.edu}
\affiliation{Center for Optical Materials Science and Engineering Technologies (COMSET), Clemson University, Clemson, SC 29634, USA}
\affiliation{Department of Materials Science and Engineering, Clemson University, Clemson, SC 29634, USA}
\affiliation{Department of Bioengineering, Clemson University, Clemson, SC 29634, USA}

\author{Lubomir Kostal}
\email[Corresponding author: ]{lubomir.kostal@fgu.cas.cz}
\affiliation{Institute of Physiology, Computational Neuroscience Group, Czech Academy of Sciences, 142 00 Prague 4, Czech Republic}

\begin{abstract}
Sampling at a raised temperature and reweighting is a standard way to
estimate expectations under a Boltzmann distribution. Which temperature
makes the estimate of a whole posterior most accurate has
remained open. We prove that for long runs of independent samples from any Boltzmann
distribution on a finite set of states, the mean Kullback--Leibler
divergence of the reweighted estimate is smallest above
twice the target temperature. Slow mixing multiplies this divergence by a
statistical inefficiency above one and increases the optimal temperature
further. The calibration of polymer probabilistic bits (p-bits) adds negative correlations between sweeps, which brings the statistical
inefficiency below one. Four such p-bits reached a given error with up
to 30 times fewer sweeps than ideal p-bits at the target temperature. With
eight p-bits and an energy barrier in the posterior, the temperature
predicted before the runs gave errors about 500 times smaller than at the target temperature.
\end{abstract}

\maketitle

Probabilistic bits (p-bits) provide a physical realization of the
stochastic binary units of a Boltzmann
machine\cite{r:hopfield82,r:ackley85,r:camsari17prx}, which weighs
competing explanations of noisy data by sampling from a Boltzmann
distribution\cite{r:ackley85,r:geman84}. Networks of stochastic magnetic tunnel
junctions factorized integers\cite{r:borders19}, learned the truth table of a
full adder\cite{r:kaiser22} and solved traveling-salesman, Max-cut and other
combinatorial problems\cite{r:si24,r:li26ne,r:yang26}. P-bit networks and single p-bits
have also been built from other
materials\cite{r:guan26,r:soh26,r:woo22,r:park22,r:rhee23}. Memristor arrays and photonic processors also use physical randomness for probabilistic computing\cite{r:lin25ncs,r:bru25ncs}. These
demonstrations addressed optimization or learning. Recently, a computer of four
p-bits based on polymer memristors\cite{r:foulger25apr,r:foukos26apr}
identified mixtures of chemicals by sampling the posterior of p-bit states at
a given target temperature\cite{r:wanfou26}. Even if the stationary distribution is
exactly the posterior, the precision of the estimated posterior depends on how often the sampler
visits each mixture and on the correlations between successive visits.

A sampler at a raised temperature visits rare mixtures more often. Reweighting the observed frequencies back to the target temperature by the corresponding Boltzmann factor
allows sampling at any
temperature\cite{r:torrie77,r:ferrenberg88,r:owen13}, and this use of a
second sampling distribution is standard in importance
tempering\cite{r:gramacy10,r:zanella19,r:zhou26}. Parallel tempering with p-bits
has served to find ground states\cite{r:grimaldi22}, and it has
been proposed as a future improvement of sampling\cite{r:chowdhury23}. For
finitely many samples, however, the sampling temperatures are not
equivalent, and it has remained open which of them makes the estimate of a
whole posterior most accurate. For independent samples,
the mean Kullback--Leibler divergence of the estimated posterior is smallest
above twice the target temperature, which corresponds to sampling from the
square root of the posterior. We derive this result for any Boltzmann
distribution on a finite set of states and show that correlations between
successive sweeps increase the optimal sampling temperature further. In
larger networks a raised temperature can also be necessary, since a sampler
at the target temperature may remain in one mode of the posterior for longer
than the run\cite{r:marinari92,r:zanella19}. The mixing time of p-bit
networks is known only for the simplest graphs\cite{r:niazi24}. On
probabilistic hardware the same slow mixing limits learned energy-based
models\cite{r:jelincic26}, but in posterior sampling the target distribution
is fixed by the data, and only the sampler can be changed.

Physical p-bits differ between devices and drift, and therefore have to be
calibrated, for example once before use, leaving errors of about 5\,\% in
absolute probability\cite{r:verdon26}. In our polymer probabilistic computer, the
controller uses the states recorded during inference to calibrate each
p-bit, and a given state thus affects the probability of subsequent
states. The resulting
negative correlations are small, but they lower the variance of the estimate, as antithetic variates do in
Monte Carlo integration\cite{r:hammersley56}.

We explain the effects of temperature and calibration by a separation known from the analysis of
neural coding\cite{r:kos10pre}. The posterior enters the mean
Kullback--Leibler divergence of the estimate through the Fisher information
matrix of the posterior probabilities, and the sampler enters through the
covariance matrix of their estimates.

\begin{figure*}
\makebox[\textwidth][c]{\includegraphics{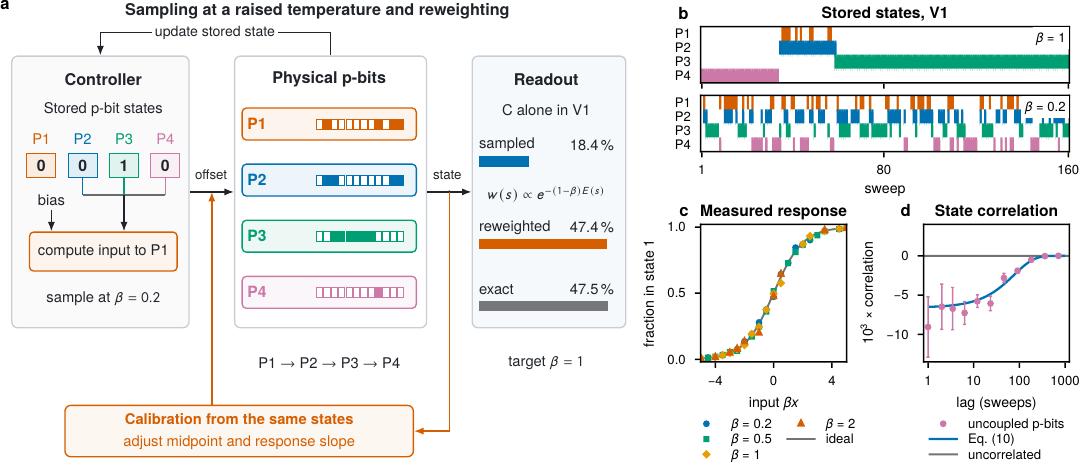}}
\caption{\textbf{Posterior sampling at different temperatures with a calibrated polymer probabilistic computer.}
\textbf{a}, At the fourth sweep of the V1 run at inverse temperature $\beta=0.2$ in
\textbf{b},
the stored state 0010 represents C alone. To update P1, the controller
combines the bias of P1 from the sensor reading with the inputs from P2--P4.
Calibration adjusts the midpoint and slope used to convert the resulting field
to a comparator offset. The strips show the first twelve sweeps displayed
in \textbf{b}. The same recorded states supply the calibration
and the mixture counts. In this run C alone occurred in 18.4\,\% of
sweeps. Reweighting the counts by $w(s)$ of Eq.~(\ref{eq:reweight}), where
$E(s)$ is the energy of mixture $s$, gives 47.4\,\% for C alone (exact
posterior, 47.5\,\%).
\textbf{b}, Stored states over 160 sweeps of the first
V1 hardware runs at $\beta=1$ and 0.2. White denotes 0. Each p-bit's
color denotes 1.
\textbf{c}, Fraction in state 1 against the input
$\beta x$ of Eq.~(\ref{eq:conditional}), pooled over all four p-bits and tasks at each temperature.
Bins contain at least 50 samples. The gray line gives the ideal logistic response.
\textbf{d}, Correlation between states of the same uncoupled p-bit (no couplings and no bias,
hence probability 1/2 of state 1) against the number of sweeps between them, averaged
over lag bins of doubling width: hardware (markers, average and standard error
over the four p-bits in two runs) and Eq.~(\ref{eq:rescorr}) with $p=1/2$
(line). Uncorrelated states give zero (gray).}
\label{fig:principle}
\end{figure*}

Figure~\ref{fig:principle} illustrates the approach on the four-p-bit
computer. On the three tasks of Ref.~\onlinecite{r:wanfou26}, whose posteriors are
known exactly, we compare 72 hardware runs at four temperatures
(Fig.~\ref{fig:tempering}). We derive the optimal sampling temperature for
independent samples and separate the effects of the correlations between
sweeps and of the calibration (Fig.~\ref{fig:coef}). In simulated random
tasks with 4, 8 and 16 chemicals, the theory still predicts the error and
the optimal sampling temperature, and an energy barrier of the posterior
determines when sampling at a raised temperature becomes necessary
(Fig.~\ref{fig:scaling}). Finally, an eight-p-bit computer tests these
predictions in hardware, at temperatures chosen before the runs
(Fig.~\ref{fig:eight}).

\section*{Results}

\subsection*{Sampling and reweighting at a raised temperature}

We used the odor-identification tasks of Ref.~\onlinecite{r:wanfou26}
(Methods). Each of the p-bits P1--P4 represents the presence ($s_i=1$) or absence
($s_i=0$) of one of four chemicals A--D. A mixture $s=(s_1,\ldots,s_4)$
produces a mean sensor response $Fs$, where the columns of the response matrix $F$ give the
responses of the four sensors to each chemical. The sensors are
virtual, and their reading $y$ is simulated for the mixture present $s^\ast$
with independent normal noise of standard deviation $\sigma$. The 16 mixtures have equal prior probabilities, and
the posterior\cite{r:wanfou26} is
$P(s\mid y)\propto\exp[-\|y-Fs\|^2/(2\sigma^2)]$.

The tasks differ in how the sensor responses overlap
(Fig.~\ref{fig:tempering}a,f,k). In V1 (competition), four mixtures
compete as explanations of the reading (Fig.~\ref{fig:tempering}b). In
V2 (symmetry), the response to C equals the summed responses to A and B,
and C alone and A+B are therefore equally probable (Fig.~\ref{fig:tempering}g). In V3 (cooperation), the
response to D partly cancels the responses to the other chemicals, and
the two most probable mixtures are B+D and the absence of all four
chemicals (Fig.~\ref{fig:tempering}l).

The controller holds the four states and updates the p-bits in the order
P1--P4, once each per sweep (Fig.~\ref{fig:principle}a,b). The sensor
model specifies the biases $b_i$ and symmetric couplings $J_{ij}$ in
the local field (Methods). For an ideal p-bit, as in a Boltzmann
machine\cite{r:ackley85,r:camsari17prx}, the field and the probability of
state 1 are
\begin{equation}
x_i=b_i+\sum_{j\ne i}J_{ij}s_j,\qquad
P(s_i=1\mid s_j,\,j\ne i)=\frac{1}{1+e^{-\beta x_i}}.
\label{eq:conditional}
\end{equation}
The parameter $\beta$ sets the input scale of the p-bits
(Fig.~\ref{fig:principle}c). In the corresponding ideal Gibbs
sampler\cite{r:geman84} the stationary distribution is
\begin{equation}
P_\beta(s)=\frac{e^{-\beta E(s)}}{Z(\beta)},\qquad
E(s)=-\sum_i b_i s_i-\sum_{i<j}J_{ij}s_i s_j,
\label{eq:tempered}
\end{equation}
where $Z(\beta)=\sum_s e^{-\beta E(s)}$. The distribution at $\beta=1$ is the
posterior, $P_1(s)=P(s\mid y)$, which we call the target, and $\beta$ is
the inverse temperature relative to it, while the devices remain at the same
physical temperature.

Let $\widehat P_\beta(s)$ be the relative frequency of mixture $s$ in $n$
sweeps, which for an ideal sampler estimates $P_\beta(s)$. We estimate the target posterior from
samples obtained at $\beta$ by weighting each observed mixture\cite{r:ferrenberg88,r:owen13} with the ratio
of the target to the Boltzmann distribution at $\beta$,
\begin{equation}
\widehat P_1(s)=\frac{\widehat P_\beta(s)\,w(s)}{\sum_{s'}\widehat P_\beta(s')\,w(s')},\qquad
w(s)=\frac{P_1(s)}{P_\beta(s)}\propto e^{-(1-\beta)E(s)}.
\label{eq:reweight}
\end{equation}
The normalization cancels the unknown partition functions, so the readout
requires only the relative energies of the observed mixtures
(Fig.~\ref{fig:principle}a). The estimate converges\cite{r:owen13} to $P_1(s)$ for an ergodic sampler with
stationary distribution $P_\beta$.

We measure the error in bits by the Kullback--Leibler (KL) divergence
\begin{equation}
D(n)=\sum_s\widehat P_1(s)\log_2\frac{\widehat P_1(s)}{P_1(s)}.
\label{eq:divergence}
\end{equation}

\subsection*{Hardware runs at four sampling temperatures}

We sampled each task at $\beta=0.2$, 0.5, 1 and 2 using four polymer
p-bits with calibration and analyzed 10\,000 sweeps of each run
(Methods). We compared these runs with 1000 simulated runs of ideal p-bits,
which follow Eq.~(\ref{eq:conditional}) exactly, at each temperature in
each task.

\begin{figure*}
\makebox[\textwidth][c]{\includegraphics{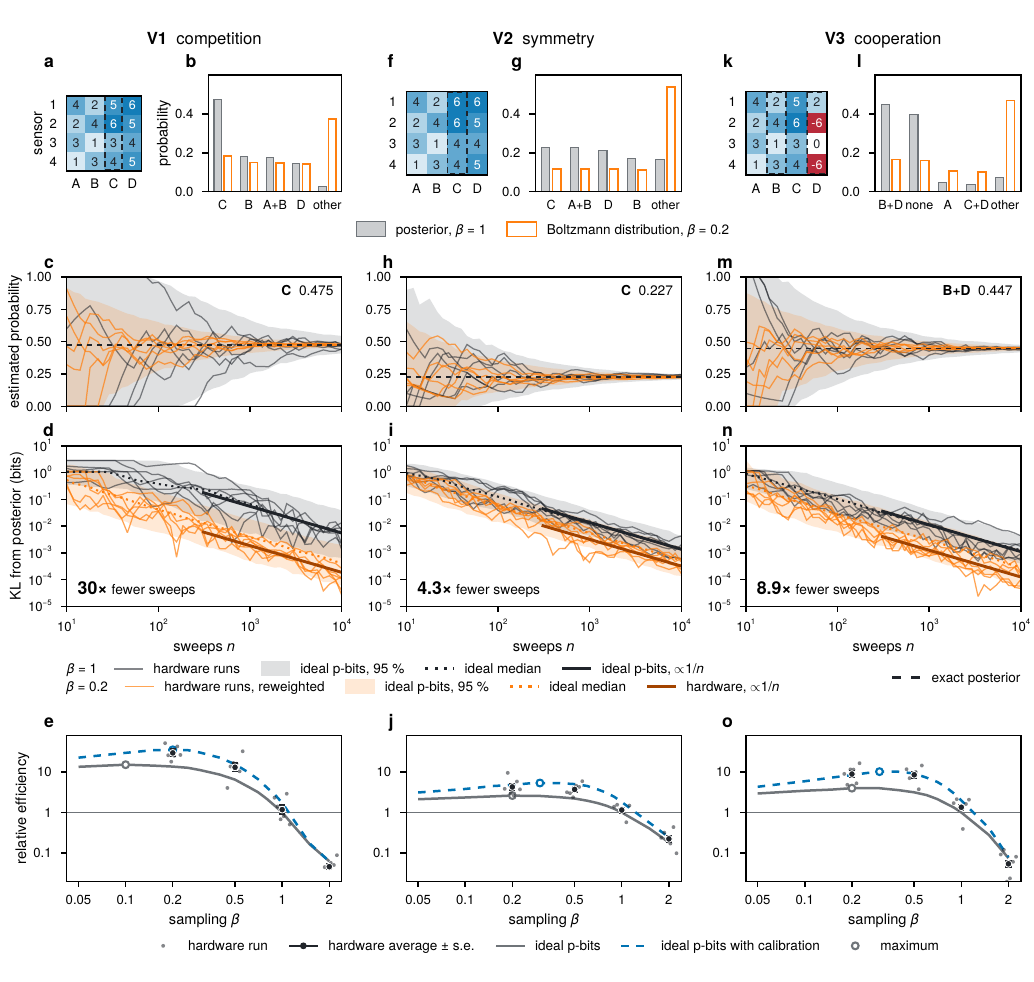}}
\caption{\textbf{Estimates of the posterior at four sampling temperatures.} Columns: tasks V1 (\textbf{a}--\textbf{e}),
V2 (\textbf{f}--\textbf{j}) and V3 (\textbf{k}--\textbf{o}).
\textbf{a,f,k}, Response matrix $F$, with the chemicals present framed.
\textbf{b,g,l}, Posterior (gray) and Boltzmann distribution at $\beta=0.2$
(orange) of the four most probable mixtures, the rest combined.
\textbf{c,h,m}, Running estimate of the probability of the mixture
present, for hardware runs at $\beta=1$ (dark) and at $\beta=0.2$ after
reweighting (orange), with the 95\,\% range of 1000 ideal runs (bands)
and the exact value (dashed).
\textbf{d,i,n}, KL divergence of the estimate from the posterior for the
hardware runs (thin lines), with the 95\,\% range of the ideal runs (bands)
and their medians (dotted). The thick lines, proportional to
$1/n$, pass through the geometric-average error over 300--10\,000 sweeps of
ideal p-bits at $\beta=1$ and of the hardware at $\beta=0.2$. Their
horizontal distance is the relative efficiency given in the panel.
\textbf{e,j,o}, Relative efficiency with respect to ideal p-bits at $\beta=1$:
hardware runs (small dots) and their geometric averages with one standard error expected
from ideal runs (large dots with bars), and simulated ideal p-bits without (gray) and
with calibration (blue, dashed), at each of 15
temperatures (Methods). Open circles mark the maxima, and the gray
horizontal line a relative efficiency of one.}
\label{fig:tempering}
\end{figure*}

The reweighted hardware estimates at $\beta=0.2$ approached the posterior
faster than the runs at $\beta=1$ in all three tasks
(Fig.~\ref{fig:tempering}c,h,m), and in V1 the runs at $\beta=1$ moved slowly
between the competing explanations (Fig.~\ref{fig:tempering}c). The KL divergence of the whole estimate was
correspondingly lower (Fig.~\ref{fig:tempering}d,i,n).
To quantify this gain, we define the relative efficiency of a condition as the factor by which it
reduces the number of sweeps needed to reach a given error, compared with
ideal p-bits sampling at $\beta=1$. Since the error decreases as $1/n$, this
factor is the same at any error, and we obtain it from lines proportional
to $1/n$ fitted to the errors on logarithmic axes
(Fig.~\ref{fig:tempering}d,i,n, thick lines, and Methods). In V1 the
hardware at $\beta=0.2$ thus needed 30 times fewer sweeps.

The relative efficiency depended on the temperature in the same way in all
three tasks (Fig.~\ref{fig:tempering}e,j,o). It was largest at $\beta=0.2$ and close to
one at $\beta=1$. It was below one at $\beta=2$, since reweighting then
assigns large weights to rarely visited mixtures.
For ideal p-bits the relative efficiency had a broad maximum near
$\beta=0.2$, and at $\beta=0.2$ and 0.5 the relative efficiency of the hardware exceeded that
of ideal p-bits by a factor of about two. Simulations that add the calibration of the
controller to ideal p-bits reproduced this excess and moved the maximum to
a lower temperature
(Fig.~\ref{fig:tempering}e,j,o, dashed, and Methods).

The reweighted runs at $\beta=0.2$
estimated all mixtures with $P_1(s)\ge10^{-9}$ within a factor of two, while
the runs at $\beta=1$ left most mixtures below $10^{-3}$ unvisited
(Extended Data Fig.~\ref{fig:maps}).

\subsection*{Second-order theory of the mean error}

To explain these gains, we consider independent runs of $n$ sweeps under
identical conditions. The estimator $\widehat P_1(s)$ of
Eq.~(\ref{eq:reweight}) then takes a different value in each run. We show
in Methods that, to leading order in the covariance of the estimator, the
mean over runs of the KL divergence $D(n)$ of Eq.~(\ref{eq:divergence}) is
\begin{equation}
\aver{D(n)}\approx\frac{1}{2\ln2}\sum_s\frac{\var\widehat P_1(s)}{P_1(s)}.
\label{eq:trace}
\end{equation}
The posterior enters Eq.~(\ref{eq:trace}) only through the weights
$1/P_1(s)$, and the sampler enters only through the variances of the estimator.
Therefore the sampling temperature, the correlations between successive
sweeps and the calibration of the p-bits affect the mean error only
through these variances. The weights are the diagonal
elements of the Fisher information matrix of the posterior probabilities,
and Eq.~(\ref{eq:trace}) has the form of the weak-signal approximation of
mutual information\cite{r:kos10pre}, with the same separation of the two
factors (Methods).

\begin{figure*}
\makebox[\textwidth][c]{\includegraphics{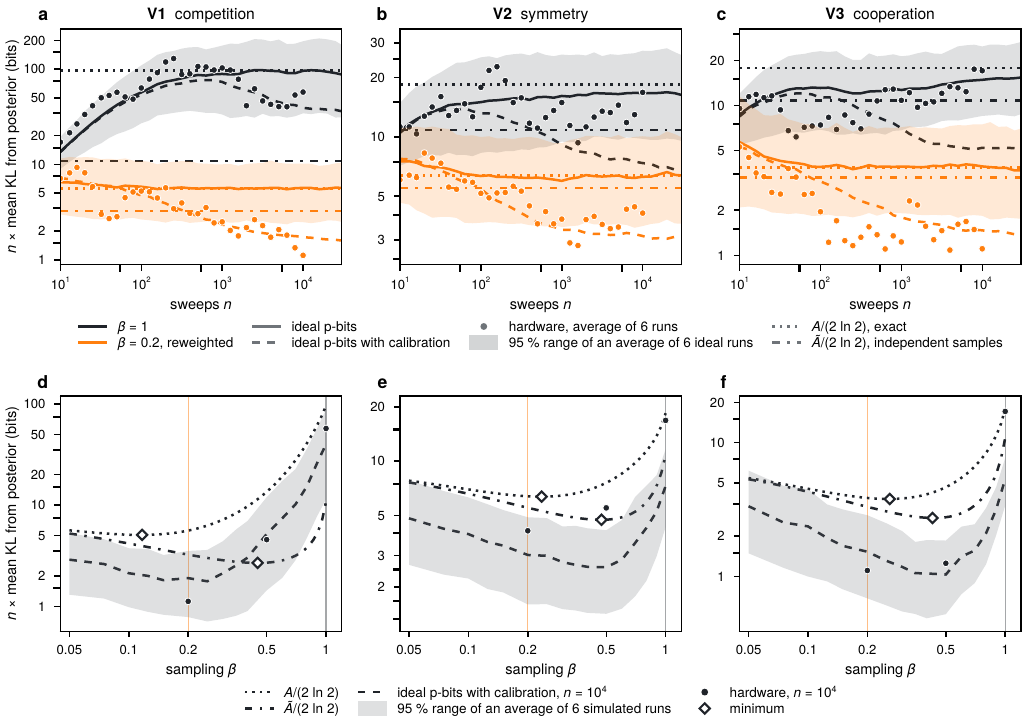}}
\caption{\textbf{Mean error against the number of sweeps and the sampling temperature.} \textbf{a}--\textbf{c}, $n$ times the mean KL
divergence of the reweighted estimate from the posterior, in bits, against
the number of sweeps $n$ for V1--V3 at $\beta=1$ (dark) and $\beta=0.2$
(orange). Solid lines give ideal p-bits and dashed lines ideal p-bits with
calibration, each the average of 1000 simulated runs.
Dots give the average of the six hardware runs, and bands the 95\,\% range of
the average of six ideal runs. For large $n$, $n\aver{D(n)}$ tends to
$A/(2\ln2)$ by Eqs.~(\ref{eq:trace}) and (\ref{eq:asyvar}). Dotted lines mark
this limit for ideal p-bits, computed exactly from the transition matrix of
one sweep, and dash-dotted lines the limit $\tilde A/(2\ln2)$ of
Eq.~(\ref{eq:Atilde}), which ignores the correlations between sweeps.
\textbf{d}--\textbf{f}, The same quantity against the sampling temperature:
the limits $A/(2\ln2)$ (dotted) and $\tilde A/(2\ln2)$ (dash-dotted), and
$n\aver{D(n)}$ after $n=10^4$ sweeps, the length of the hardware runs, for
ideal p-bits with calibration (dashed line, average of the simulated runs,
and shaded range, in which the average of six such runs falls with 95\,\%
probability) and for the hardware (dots, average of the six runs, to be
compared with the shaded range). Open diamonds mark the minima of the two
limits, and thin vertical lines $\beta=0.2$ and 1.}
\label{fig:coef}
\end{figure*}

For runs much longer than the correlation time of the sampler, the
variances decrease as $1/n$ (Methods). With the coefficient
\begin{equation}
A(\beta)=\lim_{n\to\infty}n\sum_s\frac{\var\widehat P_1(s)}{P_1(s)},
\label{eq:asyvar}
\end{equation}
Eq.~(\ref{eq:trace}) becomes $\aver{D(n)}\approx A(\beta)/(2n\ln2)$. A
sampler at a raised temperature reaches this regime earlier: in V1 the
average error of ideal runs decreased as $1/n$ almost from the start at
$\beta=0.2$, but only after about 1000 sweeps at $\beta=1$
(Fig.~\ref{fig:coef}a). The error vanishes at all temperatures as
$n$ grows, but the ratio of the error of ideal p-bits sampling at
$\beta=1$ to that of a sampler at $\beta$ tends to $A(1)/A(\beta)$, the
asymptotic relative efficiency. For ideal p-bits, whose sweeps form an exact
Gibbs sampler, we compute $A(\beta)$ exactly (Methods). For ideal p-bits with calibration, whose sweeps are only approximately
Gibbs sweeps, we estimate $A(\beta)$ from long simulated runs as $2n\ln2\,\aver{D(n)}$.

The coefficient $A$ combines two effects of the sampling temperature. Without
correlations between sweeps it reduces to the coefficient $\tilde A(\beta)$
of independent samples, Eq.~(\ref{eq:Atilde}). The correlations at all
lags, including those of slow mixing across energy barriers, multiply $\tilde A$ by
the statistical inefficiency\cite{r:friedberg70,r:allen17}
$R(\beta)=A(\beta)/\tilde A(\beta)$ (Methods). For
ideal p-bits $R$ is at least one in all three tasks at all temperatures we
evaluated. The asymptotic relative efficiency factorizes into the
relative efficiency of independent samples and the ratio of the statistical
inefficiencies,
\begin{equation}
\frac{A(1)}{A(\beta)}=\frac{\tilde A(1)}{\tilde A(\beta)}\,\frac{R(1)}{R(\beta)}.
\label{eq:factor}
\end{equation}
In V1 at $\beta=0.2$ the factors are 3.3 and 5.2, and in V2 and V3 the
relative efficiency of independent samples is the larger factor (Fig.~\ref{fig:coef}).

Long simulated runs of ideal p-bits with calibration give $A$ below $\tilde A$ at
$\beta\le0.4$ in all three tasks, by a factor of two in V1 at
$\beta=0.2$, and their statistical inefficiency is therefore below one. They estimate the
posterior with fewer sweeps than independent samples from the same Boltzmann
distribution (Fig.~\ref{fig:coef}).

Over the first $10^3$ to $10^4$ sweeps the average error of ideal p-bits with calibration
decreases faster than $1/n$ (Fig.~\ref{fig:coef}a--c). This transient
approach to the asymptotic regime resembles that found for decoding from
finite samples\cite{r:koslanpil15jne}. At the end of the hardware runs,
ideal p-bits with calibration remain below $\tilde A$ at all $\beta$ in V2 and V3,
and for $\beta\le0.3$ in V1 (Fig.~\ref{fig:coef}d--f).

\subsection*{Optimal sampling temperature for independent samples}

We separate the effect of the sampling temperature from that of the
correlations between sweeps by considering independent samples from $P_\beta$,
reweighted to the target with Eq.~(\ref{eq:reweight}). For $N$ p-bits,
the coefficient $\tilde A(\beta)$ of Eq.~(\ref{eq:Atilde}) equals $2^N-1$
at $\beta=1$ and is at most
$(\sum_sP_1(s)^{1/2})^2$ at $\beta=0.5$ (Supplementary Note~1).

The minimum of $\tilde A(\beta)$ lies below $\beta=0.5$ for any posterior,
and above $\beta=0$ unless the most probable mixture has a probability above
$1-2^{-N/2}-2^{-N}$, which becomes very unlikely as $N$ grows (Supplementary
Note~1). In V1--V3 it lies close to $\beta=0.5$
(Fig.~\ref{fig:coef}d--f), and in long runs a given mean error needs two to
four times fewer independent samples at $\beta=0.5$ than at $\beta=1$. For
equal prior probabilities, $P_{1/2}$ is the posterior that the same reading
would give with twice the variance of the sensor noise.

For independent samples from an arbitrary distribution $q$ in place of
$P_\beta$, Eq.~(\ref{eq:Atilde}) is smallest for $q\propto\sqrt{P_1(1-P_1)}$,
by the Cauchy--Schwarz inequality, with the value
$A^\ast=\big(\sum_s\sqrt{P_1(s)[1-P_1(s)]}\big)^2$. The same distribution is
optimal for the mean KL divergence in noise-contrastive estimation of a
categorical model\cite{r:chehab22}. It is not a pairwise Boltzmann distribution, so
p-bits cannot sample it, but in V1--V3 the smallest $\tilde A(\beta)$
exceeds $A^\ast$ by less than 1\,\%. Ideal p-bits with calibration reach coefficients below $A^\ast$ in long
simulated runs at $\beta=0.2$ in all three tasks.

Correlations between successive sweeps of ideal p-bits are zero at
$\beta=0$ and grow with $\beta$ for $\beta<0.5$, and the optimum of $A$
therefore lies at lower $\beta$. The exact coefficient
$A(\beta)$ is smallest at $\beta=0.1$ to 0.3 in V1--V3
(Fig.~\ref{fig:coef}d--f), and simulated ideal p-bits with calibration had their largest
relative efficiency between this optimum and that of independent samples
(Fig.~\ref{fig:tempering}e,j,o).

\subsection*{Correlations introduced by the calibration}

P-bits with calibration reach coefficients below
$\tilde A$ (Fig.~\ref{fig:coef}) because the calibration affects
successive states of each p-bit. The controller tracks the midpoint and
slope of each p-bit from its recorded states (Methods). For p-bit $i$ at
input $z=\beta x_i$, let
$p=1/(1+e^{-z})$ be the probability of state 1 that the controller sets. After state 1,
the tracked midpoint makes state 1 less probable at the next updates.
After state 0, it makes state 1 more probable. Successive deviations $s_i-p$
of each p-bit are
therefore slightly negatively correlated over hundreds of sweeps
(Fig.~\ref{fig:principle}d), which lowers the variance of the visit counts,
as antithetic variates do\cite{r:hammersley56}. Herding feeds back the
difference between the target and the generated states in the same
way\cite{r:welling09,r:chen16}, but its states are deterministic, while those
of p-bits with calibration remain random. In the hardware at
$\beta=0.2$, the variance of the summed deviations $s_i-p$ over blocks of
1000 updates was about a tenth of its value for independent states, as for
simulated ideal p-bits with calibration. For ideal p-bits it was close to that
value.

These correlations account for the excess of the hardware over ideal
p-bits at $\beta\le0.5$ (Fig.~\ref{fig:tempering}e,j,o). The effect decreases at
higher $\beta$, where most inputs are large. There $p(1-p)$ is small, and
the correlations are weaker and extend over more sweeps
(Extended Data Fig.~\ref{fig:rescorr}). The calibration leaves the
stationary distribution of the samples unbiased to within $10^{-6}$ bit at
$\beta\le0.4$ in all three tasks (Methods).

\subsection*{Random tasks with 4 to 16 p-bits}

To test whether these results extend beyond four p-bits, we simulated
15 random odor-identification tasks for each of $N=4$, 8 and 16 chemicals, with as
many sensors as chemicals and posterior entropies of 1, 2 or 3 bits
(Methods). The posterior of a task with 16 chemicals extends
over 65\,536 mixtures, most of which a run of $10^4$ sweeps never visits.
We therefore coarse-grain the posterior, grouping together the mixtures with
$P_1(s)<\theta=10^{-3}$, and measure the error by the KL divergence $D_\theta(n)$
between the estimated and the exact coarse-grained posterior (Methods).
Eq.~(\ref{eq:trace}) then holds with a coefficient $A_\theta(\beta)$, computed
from the sweep of ideal p-bits (Methods).

The theory applies at a temperature where the series for $A_\theta$ converges within
2000 sweeps, that is, where the chain mixes well within a run (Methods).
Where it applies, the theory predicted the average error of the simulated
runs (Fig.~\ref{fig:scaling}d). For each task we chose, before any run,
the sampling temperature $\beta^\ast$ with the smallest $A_\theta$ among the
simulated temperatures at which the theory applies. The simulated error
at $\beta^\ast$ was within 10\,\% of the smallest simulated error in all
tasks.

The relative efficiency of sampling at $\beta^\ast$ was an order of magnitude
larger with 8 and 16 chemicals than with 4 (Fig.~\ref{fig:scaling}a--c), while
$\beta^\ast$ decreased with the number of chemicals and was at most $0.5$ in all tasks.
Independent samples from $P_{\beta^\ast}$ would be less efficient than at
$\beta=1$ in all tasks with 16 chemicals and in 6 of the 15 with 8, since the tempered
distribution spreads the sweeps over many mixtures of small posterior
probability. In these tasks the gain arises only from the faster mixing (Methods).

Ideal p-bits with calibration at $\beta^\ast$ reached errors below those of independent
samples from $P_{\beta^\ast}$ in all tasks with 4 chemicals, as in V1--V3. The relative efficiency of ideal p-bits with calibration over ideal p-bits at
$\beta^\ast$ decreased from a median of about two with 4 chemicals to one with
16 (Fig.~\ref{fig:scaling}a--c, dashed, and Methods).

\subsection*{Energy barriers and slow mixing}

\begin{figure*}
\makebox[\textwidth][c]{\includegraphics{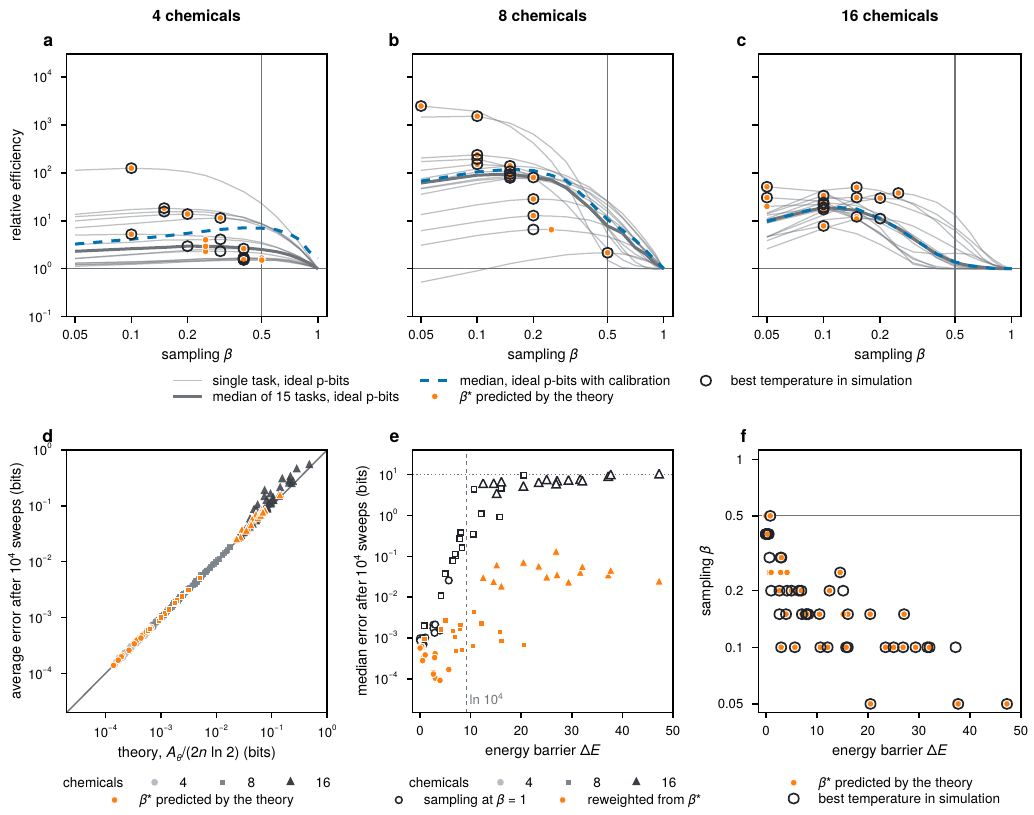}}
\caption{\textbf{Sampling at a raised temperature with 4, 8 and 16 p-bits
(simulation).} Random tasks with $N$ chemicals and $N$ sensors, 15 for each
$N$, sampled by ideal p-bits without and with calibration in 1000 runs of $10^4$ sweeps at
each of 13
temperatures. The error is the coarse-grained divergence $D_\theta$ of
Eq.~(\ref{eq:coarse}) with $\theta=10^{-3}$.
\textbf{a}--\textbf{c}, Relative efficiency with respect to ideal p-bits at
$\beta=1$, as in Fig.~\ref{fig:tempering}e,j,o: single tasks (thin lines), the median over the tasks for ideal p-bits (gray) and for ideal
p-bits with calibration (blue, dashed), and the
temperature $\beta^\ast$ predicted by the theory for each task, the one with the
smallest predicted error $A_\theta/(2n\ln2)$ of Eq.~(\ref{eq:trace}) among the
temperatures at which the theory applies (orange dots). Open circles mark the
temperature with the largest simulated relative efficiency in each task, and
the gray vertical line $\beta=0.5$, twice the target temperature. Where the
theory does not apply at $\beta=1$ (Methods), as in most tasks with 8 and 16
chemicals, the relative efficiency grows with the length of the run and is a
lower bound.
\textbf{d}, Average error at the end of the runs against the prediction
$A_\theta/(2n\ln2)$ of Eq.~(\ref{eq:trace}), for all tasks and temperatures
at which the theory applies (Methods). Orange marks $\beta^\ast$, and the gray line equality. The
standard errors of the simulated averages are below 10\,\%.
\textbf{e}, Median error at the end of the runs against the energy barrier
$\Delta E$, for sampling at $\beta=1$ (open) and at $\beta^\ast$ with
reweighting (orange). Dashed line, $\Delta E=\ln10^4$; dotted line, the
largest possible error $\log_2(1/\theta)$. \textbf{f}, The temperatures marked in
\textbf{a}--\textbf{c} against the energy barrier $\Delta E$ of each task, with the gray
line $\beta=0.5$. In \textbf{d} and \textbf{e} the marker shape gives the number of chemicals.}
\label{fig:scaling}
\end{figure*}

The energy barrier of a posterior predicts when sampling at the target
temperature does not mix. In the tasks with 16 chemicals, sampling at a
raised temperature became necessary. Reweighting from $\beta^\ast$ gave median
errors of at most 0.12 bit at the end of the runs, while the median error of ideal
p-bits sampling at $\beta=1$ was 3.2 to 9.8 bits (Fig.~\ref{fig:scaling}e).

We characterize each task by its energy barrier $\Delta E$, the height of the
lowest saddle above a local minimum on the way to the most probable mixture,
maximized over all local minima (Methods). At low temperature the mixing time of single-flip dynamics grows
as $e^{\beta\Delta E}$ to leading exponential
order\cite{r:hajek88,r:nardi16}, for Gibbs updates as for Metropolis
updates\cite{r:ingrassia94}. Sampling at $\beta=1$ with $n$ sweeps can
therefore mix only if $\beta\Delta E$ does not exceed $\ln n$. Judged by the error, sampling at $\beta=1$ mixed in all tasks with
$\Delta E\le5$, while in the tasks with $\Delta E\ge\ln10^6$, that is, with
mixing times longer than 100 runs, its median errors were at least
0.9 bit (Fig.~\ref{fig:scaling}e). The barrier increased with the number of
chemicals. In V1--V3 it is at most 4.0, and the runs at $\beta=1$ mixed.
V1, with the largest barrier, has the largest ratio of the statistical
inefficiencies.

Slow mixing also prevented sampling at $\beta=1$ from identifying the most probable
mixture: in the task with the largest barrier none of the runs at $\beta=1$
visited it, while reweighting from $\beta^\ast$ identified the most probable mixture in most runs of
all but one task.

The barrier also predicts the optimal sampling temperature
(Fig.~\ref{fig:scaling}f). In
Eq.~(\ref{eq:Aseries}), the correlations of slow mixing across the barrier
extend over the mixing time, and the statistical inefficiency increases
about as $e^{\beta\Delta E}$. Therefore
$\beta^\ast=\arg\min_\beta A_\theta(\beta)\approx\arg\min_\beta\,[\ln\tilde A_\theta(\beta)+\beta\Delta E]$,
which is the optimum of independent samples without a barrier and lies at
lower $\beta$ with a barrier.
Chosen
in this way, without a fitted constant, the sampling temperature gave errors
within 8\,\% of those at the optimum in V1--V3. Unlike the choice from $A_\theta$, whose
series has to be summed over the mixing time of the chain, this choice needs
only $\Delta E$, computed once, and $\tilde A_\theta$, a single sum over the
mixtures at each temperature.

\subsection*{Hardware runs with eight p-bits}

\begin{figure*}
\makebox[\textwidth][c]{\includegraphics{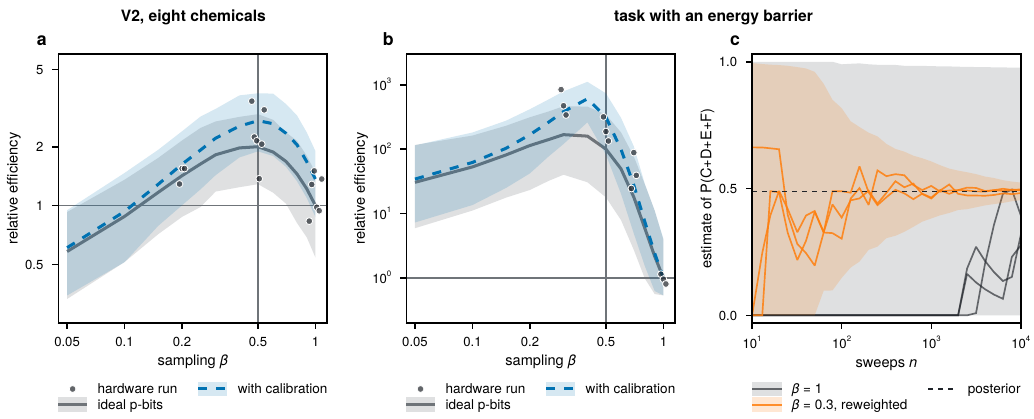}}
\caption{\textbf{Sampling at a raised temperature with eight polymer p-bits.}
\textbf{a}, Relative efficiency with respect to ideal p-bits at $\beta=1$ in
V2 with eight chemicals, against the sampling temperature: hardware runs
(dots, six at $\beta=1$ and 0.5 and three at $\beta=0.2$), and 1000
simulated runs of ideal p-bits (gray) and of ideal
p-bits with calibration (blue, dashed) at each temperature, with their
relative efficiency (lines) and the 95\,\% range of single runs (bands). The
gray vertical line marks $\beta=0.5$. \textbf{b}, The same for the task with
an energy barrier, with three hardware runs at each of $\beta=1$, 0.7, 0.5
and 0.3. \textbf{c}, Running estimate of the probability of C+D+E+F in the
task of \textbf{b}, for the hardware runs at $\beta=1$ (dark) and at
$\beta=0.3$ after reweighting (orange), with the 95\,\% range of 1000 ideal
runs (bands) and the posterior (dashed). In \textbf{a} and \textbf{b} the
error is the coarse-grained divergence $D_\theta$ of Eq.~(\ref{eq:coarse})
with $\theta=10^{-3}$.}
\label{fig:eight}
\end{figure*}

We tested these predictions with a computer of eight polymer p-bits (Methods).
The first of two tasks is V2 with eight chemicals and eight sensors,
in which C alone and A+B are again equally probable. Sampling at
$\beta=0.5$ and reweighting needed half the sweeps of sampling at $\beta=1$,
as predicted before the runs, and the runs at $\beta=0.2$ were within their
predicted range (Fig.~\ref{fig:eight}a). The relative efficiency of the eight p-bits
at $\beta=1$ was close to one, as with the four p-bits.

The second task has two explanations of nearly equal probability, C+D+E+F
and A+B+G+H, separated by an energy barrier $\Delta E=12.8$ (Methods). Sampling at $\beta^\ast=0.3$, the temperature with the
smallest $A_\theta$, identified before the runs, gave reweighted estimates with
errors about 500 times smaller than at $\beta=1$ (Fig.~\ref{fig:eight}b),
within the range predicted for ideal p-bits with calibration. The three runs at $\beta=1$
moved between the two explanations only two to four times in $10^4$
sweeps, as ideal p-bits do, while the runs at the raised temperatures moved
between them 45 to 564 times (Fig.~\ref{fig:eight}c). In this task, however,
minimizing $\ln\tilde A_\theta(\beta)+\beta\Delta E$ would give $\beta=0.05$,
where ideal p-bits are about five times less efficient than at $\beta^\ast$. The relaxation time at $\beta=1$ is
only about $0.01\,e^{\Delta E}$ (Methods), and $\beta\Delta E$ thus predicts too large an
increase in the mixing time at intermediate temperatures.

\section*{Discussion}

In all three odor-identification tasks, and with eight p-bits, sampling at a
raised temperature gave a more accurate estimate of the posterior than
sampling at $\beta=1$, although the reading is the same at all sampling temperatures. The Fisher
information matrix of the posterior probabilities gives a rare mixture more
weight in the KL divergence than a common one, and a higher sampling
temperature allocates more sweeps to rare mixtures. For independent samples of any Boltzmann distribution on a finite
set of states, the optimal sampling temperature lies above twice the target
temperature (Supplementary Note~1). Correlations between successive sweeps
increase it further, by an amount that the energy barrier of the posterior
predicts, and the calibration of our p-bits lowers it.

Importance tempering also chooses the sampling
distribution\cite{r:gramacy10,r:zanella19,r:zhou26}. Unlike the tempered
Gibbs sampler of Ref.~\onlinecite{r:zanella19}, our controller updates
the p-bits in a fixed order and rescales all inputs by the same factor,
which allows us to calculate the error per Gibbs sweep from the model of
each task. The gains refer to the probabilities of all mixtures, and the
estimation of a single marginal probability can favor a different
temperature.

In the tasks with 16 p-bits, and in some with 8, only a raised temperature
yielded a correct estimate. The barrier
determines, before any sampling, whether a run of a given length mixes at a given
temperature, while broad-histogram methods adapt their ensemble during
sampling\cite{r:trebst04}. A
raised temperature does not guarantee mixing in general, since narrow and
wide modes of comparable probability slow tempered samplers as
well\cite{r:woodard09}. The theory and the barrier use the energies of all
$2^N$ mixtures. The sampling
itself, however, needs only the energies of the visited mixtures.

The calibration made the four physical p-bits more efficient than ideal ones,
because a recorded state changes the calibration
applied to later updates of the same p-bit. Feedback has also been used to
stabilize switching probabilities in magnetic tunnel
junctions\cite{r:zhang25pra}.

Tests of larger probabilistic hardware have yet to separate finite
thermalization and calibration drift from other sources of
error\cite{r:amico26}. Sampling at a
raised temperature reduces the time to thermalize, and calibration from
the recorded states\cite{r:wanfou26} follows drift and also lowers the
variance of the estimate.

\section*{Methods}

\subsection*{Polymer probabilistic computer and update schedule}

We used the four-p-bit computer of Ref.~\onlinecite{r:wanfou26}. Each p-bit
contains an ITO/pB6CC/Al memristor\cite{r:foukos26acs} in a voltage divider
with a 1\,M$\Omega$ load resistor at a fixed supply voltage $V_{\mathrm{DD}}=2.0$\,V. Its buffered midpoint
voltage $V_{\mathrm{mvd}}$ is compared with
$V_{\mathrm{ref}}=\widehat V_{\mathrm{mvd}}+V_{\mathrm{offset}}$, where $\widehat V_{\mathrm{mvd}}$ is a running
baseline of $V_{\mathrm{mvd}}$. The comparator is high while $V_{\mathrm{mvd}}<V_{\mathrm{ref}}$.
P1--P4 correspond to chemicals A--D.
A microcontroller reads each p-bit about every 10\,ms. The controller on
a personal computer holds the logical states, calculates their local fields
and updates P1--P4 sequentially. The offset that gives the input $z_i=\beta x_i$ is
\begin{equation}
V_{\mathrm{offset},i}=V_i^\circ+\frac{z_i}{k_i},
\label{eq:offset}
\end{equation}
where $V_i^\circ$ and $k_i$ are the tracked midpoint and slope. The first
reading after the new offset is set supplies the stored state. A sweep took
about 0.1\,s, and all comparisons in this paper are per sweep.

Each ideal single-p-bit update preserves $P_\beta$. The full sweep therefore
preserves the same distribution even when the fixed update order makes
it nonreversible\cite{r:geman84}.

\subsection*{Calibration and its simulation}

In this section we omit the index $i$ of the p-bit. As in
Ref.~\onlinecite{r:wanfou26}, the controller tracks the midpoint $V^\circ$ and
the slope $k$ of the logistic response of each p-bit and uses them in
Eq.~(\ref{eq:offset}). It changes them only at updates whose input $z$
gives $0.01\le p\le0.99$, where $p=1/(1+e^{-z})$ is the probability
of state 1 that the controller sets, since the tails of the devices may
deviate from the logistic response\cite{r:wanfou26}. We number only these updates, with the index $m$.
With the recorded state $s(m)$, the midpoint changes as
\begin{equation}
V^\circ(m)=V^\circ(m-1)-\eta_V\,\frac{s(m)-p(m)}{k(m-1)},
\label{eq:midpoint}
\end{equation}
with the learning rate $\eta_V$ of Ref.~\onlinecite{r:wanfou26}, and the slope
changes by the corresponding rule of that work. The controller calibrates
the response at the start of each series of runs and carries the estimates
from run to run.

For a p-bit whose slope is at the correct value and whose input is fixed, the
deviation of the tracked midpoint from that of the device follows, to first
order, a first-order autoregressive process driven by the recorded states.
The states follow a first-order autoregressive moving-average process with
the coefficients $1-\eta_Vp(1-p)$ and 1 (Ref.~\onlinecite{r:box94}, Sec.~3.4.3).
The states at updates 0 and $m\ge1$ are then correlated as
\begin{equation}
\mathrm{corr}[s(0),s(m)]=-\frac{\eta_Vp(1-p)}{2}\,[1-\eta_Vp(1-p)]^{m-1}.
\label{eq:rescorr}
\end{equation}
These correlations are small, but they extend over about $1/[\eta_Vp(1-p)]$
updates and add up to $-1/2$. The variance of a sum of states therefore stops
growing once the number of updates exceeds this range. With $p(1-p)$
replaced by its average over the recorded updates, Eq.~(\ref{eq:rescorr}) also
reproduces the size and range of the correlations of $s-p$ in the coupled
runs of the simulations and of the hardware at $\beta\le1$
(Extended Data Fig.~\ref{fig:rescorr}). At a lag of one sweep the hardware correlation is
more negative than predicted at all three temperatures.

The calibration keeps the summed deviations $s-p$ of each p-bit close to zero, since by Eq.~(\ref{eq:midpoint}) they are
proportional to the change of the tracked midpoint, which remains near the midpoint of the device. The visit count of a
mixture, however, depends on the deviation $s-p$ of a p-bit only at the updates at which all other p-bits are in the
states of that mixture. The calibration therefore lowers the resulting variance only by about the fraction of such updates,
which is small in the random tasks with 16 chemicals (Fig.~\ref{fig:scaling}a--c).

In the simulations of ideal p-bits with calibration, each p-bit responds to its offset
with a logistic response of fixed midpoint and slope. The estimates of the
controller start at these values and change as in the hardware, and
the p-bit is thus ideal until the first change. Every later departure from an ideal p-bit is due to the calibration. Each task and temperature has 1000 simulated runs of ideal p-bits without and
with calibration, with the initial state, update order and run length of
the hardware runs. For the coefficients of ideal p-bits with calibration
(Fig.~\ref{fig:coef}), 1000 runs of $10^5$ sweeps are simulated at each
temperature. The temperature scans of
Fig.~\ref{fig:tempering} use $\beta=0.05$ to 0.3 in steps of 0.05, 0.4 to 1 in steps
of 0.1, 1.5 and 2. Pooled over 200 runs of $10^6$ sweeps, the reweighted
estimate of ideal p-bits with calibration lies less than $10^{-6}$ bit from the posterior
at $\beta\le0.4$ in all three tasks. In V1 at $\beta$ from 0.5 to 1 the
calibration biases the stationary distribution, and at $\beta=0.5$ the error
of ideal p-bits with calibration exceeds that of ideal p-bits after about $10^5$ sweeps,
ten times the length of the hardware runs.

\subsection*{Inference tasks and hardware records}

The three tasks are the prescribed odor-identification problems V1--V3 of
Ref.~\onlinecite{r:wanfou26}. The sensor readings are simulated. The posterior
sampling uses physical p-bits. A mixture $s^*$ gives the reading
$y=Fs^*+\sigma\xi$, where $F$ is the response matrix and the components of
$\xi$ are independent standard normal variables. All 16 mixtures have equal prior probability.
The Gaussian likelihood gives
\begin{equation}
b_i=\frac{(F^\top y)_i-\tfrac12(F^\top F)_{ii}}{\sigma^2},\qquad
J_{ij}=-\frac{(F^\top F)_{ij}}{\sigma^2}\quad(i\ne j),\qquad J_{ii}=0.
\label{eq:task}
\end{equation}
We kept the matrices, noise levels and readings of those tasks fixed.

The dataset consists of 72 runs at fixed temperature, six per task and
temperature, and the two runs without biases and couplings of
Fig.~\ref{fig:principle}d. Each run started at $s=(0,0,0,0)$, and we analyzed
10\,000 sweeps per run.
After 10\,000 sweeps, the KL
divergence of the frequencies from $P_\beta$ was within the central
95\,\% range of matched ideal runs in 61 of the 72 hardware runs, below it
in seven and above it in four. The matched ideal runs are 1000 simulated
ideal runs with the same task, temperature, initial state and update order.

The relative efficiency of a condition is computed from the average of
$\log_{10}[nD(n)]$ over its runs and over logarithmically spaced $n$ from 300
to 10\,000, in the same way for hardware and simulated runs. This average
fits a line proportional to $1/n$ to the errors on logarithmic axes by least
squares, and it is less affected by single runs far above the rest than
the average of the errors.

\subsection*{Eight-p-bit computer and its tasks}

The eight-p-bit computer extends the four-p-bit computer of
Ref.~\onlinecite{r:wanfou26} to eight circuits, with the same controller,
calibration and fixed update order, and about 16\,ms per update. In V2 with
eight chemicals, sensor $a$ responds 5 to chemical $a$, 3 to its two
neighbors and 1 to the others, except that the response to C equals the summed responses
to A and B. C is present, $\sigma=3$ and the reading is taken without noise.
C alone and A+B are therefore the two most probable mixtures, with equal
probability. The biases and couplings of the task with an energy barrier
were chosen numerically, with all inputs $|x|\le6$, to maximize the barrier
between two explanations of nearly equal probability. Its explanations
C+D+E+F and A+B+G+H have posterior probabilities 0.489 and 0.488. The
relaxation time of ideal p-bits, $-1/\ln|\lambda_2|$ for the eigenvalue $\lambda_2$
of second largest modulus of the transition matrix of a sweep, is about
3600 sweeps at $\beta=1$, compared with 90, 10 and 2 sweeps at $\beta=0.7$, 0.5 and 0.3. Each
run started at $s=(0,\ldots,0)$, and we analyzed 10\,000 sweeps per run. The
predicted gains and the temperature $\beta^\ast$ were computed before the
runs, from simulations of ideal p-bits without and with calibration as for the four-p-bit
computer.

\subsection*{Mean KL divergence as the information of a channel}

We regard the estimator $\widehat P_1$, a random vector with the 16
components $\widehat P_1(s)$, as the input of an information channel whose
response is a single mixture $S$ drawn from the estimate. For an estimate
$\hat p_1$, that is, one value of $\widehat P_1$, the channel is defined by
the transition probability
\begin{equation}
\pr(S=s\mid\widehat P_1=\hat p_1)=\hat p_1(s).
\label{eq:channel}
\end{equation}
The input is continuous, and the response takes 16 discrete values. For
small input fluctuations, that is, when all relative deviations
$[\widehat P_1(s)-P_1(s)]/P_1(s)$ are small, the mutual information is given
by the weak-signal approximation\cite{r:kos10pre}, in bits,
\begin{equation}
I(\widehat P_1;S)\approx\frac{1}{2\ln2}\tr(\mathcal J\Sigma_n)
=\frac{1}{2\ln2}\sum_{s,s'}\mathcal J(s,s')\,\Sigma_n(s,s'),
\label{eq:weak}
\end{equation}
where $\Sigma_n$ is the covariance matrix of the input and $\mathcal J$ the
Fisher information matrix of the channel with respect to the input,
evaluated at $\hat p_1=P_1$.

In our case the distribution of the response is $\aver{\widehat P_1}$, and
the definition of the mutual information gives exactly
\begin{equation}
I(\widehat P_1;S)=\aver{D(n)}-\kl{\aver{\widehat P_1}}{P_1}.
\label{eq:IvsD}
\end{equation}
The correction is the KL divergence of the
mean estimate from the posterior. The bias of the ratio estimate\cite{r:owen13} is of order $1/n$, and the correction is therefore of order $1/n^2$,
that is, of second order in the covariance of $\widehat P_1$, and
disappears at the order of Eq.~(\ref{eq:weak}), i.e.,
$I(\widehat P_1;S)\approx\aver{D(n)}$.

By Eq.~(\ref{eq:channel}),
$\partial\ln\pr(S=r\mid\widehat P_1=\hat p_1)/\partial\hat p_1(s)
=\delta_{rs}/\hat p_1(r)$, where $\delta_{rs}$ is the Kronecker delta, and
\begin{equation}
\mathcal J(s,s')=\sum_r\hat p_1(r)\,\frac{\delta_{rs}}{\hat p_1(r)}\,
\frac{\delta_{rs'}}{\hat p_1(r)}=\frac{\delta_{ss'}}{\hat p_1(s)}.
\label{eq:fisher}
\end{equation}
The Fisher information matrix is diagonal, as for the memoryless channels
of Ref.~\onlinecite{r:kos10pre}. Hence the covariances between different
components do not contribute at this order, and
Eqs.~(\ref{eq:weak})--(\ref{eq:fisher}) with $\Sigma_n(s,s)=\var\widehat P_1(s)$
give Eq.~(\ref{eq:trace}).

For ideal p-bits the recorded mixtures form a Markov chain, and the first-order
expansion of the ratio in Eq.~(\ref{eq:reweight}) by the delta method\cite{r:owen13} gives, as in histogram
reweighting\cite{r:ferrenberg95} and importance tempering\cite{r:zanella19},
\begin{equation}
A(\beta)=\sum_s\frac{\var h_s}{P_1(s)}\Big[1+2\sum_{t=1}^\infty\rho_s(t)\Big],
\label{eq:Aseries}
\end{equation}
where $h_s(r)=w(r)[\delta_{rs}-P_1(s)]$ is evaluated at the mixture $r$
recorded after each sweep, and
$\var h_s$ and $\rho_s(t)$ are the variance of $h_s$ in a stationary run
and its correlation at a lag of $t$ sweeps. The
transition matrix $T$ of the chain is the product of the four single-p-bit
updates of Eq.~(\ref{eq:conditional}). All elements of $T$ are positive, so the chain
is regular, and the covariances of the relative frequencies, and with them
the variances in Eq.~(\ref{eq:trace}), decrease as $1/n$
(Ref.~\onlinecite{r:kemsne76}, Theorems 4.1.2 and 4.6.1). The series of
Eq.~(\ref{eq:Aseries}) is summed with the fundamental matrix $\mathcal Z$ of
the chain, the inverse of the matrix with elements
$\delta_{rr'}-T(r,r')+P_\beta(r')$ (Ref.~\onlinecite{r:kemsne76},
Definition 4.3.2). For a function $h$ of the mixture with zero mean under
$P_\beta$, $\mathcal Zh=\sum_{t\ge0}T^th$, and since $h_s$ has zero mean, the
asymptotic variance of its average over a run (Ref.~\onlinecite{r:kemsne76},
Theorem 4.6.1, and Ref.~\onlinecite{r:peskun73}) is
\begin{equation}
\lim_{n\to\infty}n\var\widehat P_1(s)=\sum_rP_\beta(r)\,h_s(r)\,[2(\mathcal Zh_s)(r)-h_s(r)],
\label{eq:closed}
\end{equation}
which with Eq.~(\ref{eq:asyvar}) gives $A(\beta)$ exactly. Without
correlations between sweeps only the first term of Eq.~(\ref{eq:Aseries})
remains. The variance of $h_s$ under $P_\beta$ is
$\var h_s=[1-2P_1(s)]\,P_1(s)^2/P_\beta(s)+P_1(s)^2\sum_rP_1(r)^2/P_\beta(r)$, and
summing $\var h_s/P_1(s)$ over the mixtures gives
\begin{equation}
\tilde A(\beta)=\sum_s\frac{P_1(s)[1-P_1(s)]}{P_\beta(s)},
\label{eq:Atilde}
\end{equation}
which equals 15 at $\beta=1$.

\subsection*{Random tasks with more p-bits}

Each random task has $N$ chemicals and $N$ sensors. The elements of $F$
are drawn independently and uniformly from the integers 1 to 6, 
the range of the responses in V1 and V2 (Fig.~\ref{fig:tempering}a,f).
The mixture
present $s^\ast$ is drawn uniformly from the $2^N$ mixtures, and $\xi$ from the
standard normal distribution. For each task, $\sigma$ is set by bisection
so that the posterior of the reading $y=Fs^\ast+\sigma\xi$ has an entropy of
1, 2 or 3 bits, and Eq.~(\ref{eq:task}) gives $b$ and $J$. There are five
tasks for each size and entropy. Ideal p-bits without and with calibration are simulated
as for V1--V3, with the update order P1 to P$N$, the initial state
$s=(0,\ldots,0)$ and runs of $10^4$ sweeps, in 1000
runs at each of the temperatures $\beta=0.05$ to 0.3 in steps of 0.05 and
0.4 to 1 in steps of 0.1. The error measure, the rule for the
applicability of the theory and the choice of $\beta^\ast$ were fixed on
development tasks with 4, 8 and 12 chemicals before the tasks reported here
were generated. In the simulations and in the theory the probability of
state 1 is restricted to $[10^{-10},1-10^{-10}]$, since at the largest
inputs it is otherwise rounded to 0 or 1. Uniform sampling at $\beta=0$ needed more sweeps than sampling at
$\beta^\ast$, by a median factor of 46 with 16 chemicals. A single
temperature, $\beta=0.1$, was within a factor of two of the best relative
efficiency on the temperature grid in all but three of the 45 tasks of
Fig.~\ref{fig:scaling}. The relative efficiency of independent samples,
$\tilde A_\theta(1)/\tilde A_\theta(\beta^\ast)$, was below one in all tasks with 16
chemicals and in 6 of the 15 with 8. The median relative efficiencies at
$\beta^\ast$ were about 3, 95 and 24 with 4, 8 and 16 chemicals. The same simulation
includes 15 tasks each with 6 and 12 chemicals. Their medians, about 130 and 60, are
of the same order as those with 8 and 16 chemicals, and the contribution
of the calibration lies between those of the neighboring sizes in
Fig.~\ref{fig:scaling}. The fixed temperature $\beta=0.1$ was within a factor of two of
the best in 27 of these 30 tasks. The theory also applied at $\beta=1$ in all but one
task with 4 chemicals, and there the asymptotic relative efficiency
$A_\theta(1)/A_\theta(\beta^\ast)$ agreed with the relative efficiency within
40\,\%.

\subsection*{Coarse-grained error and its theory}

We coarse-grain the posterior with a threshold $\theta$: the mixtures with
$P_1(s)<\theta$ form one group, and each of the other mixtures forms a group of its own.
If the probability of the first group is positive but below $\theta$, the least
probable of the other mixtures join it until it reaches $\theta$, so that all
groups have probability at least $\theta$. The groups depend only on the posterior
and are the same for all samplers and temperatures. The coarse-grained
error is
\begin{equation}
D_\theta(n)=\sum_c\widehat P_1(c)\log_2\frac{\widehat P_1(c)}{P_1(c)},
\label{eq:coarse}
\end{equation}
where $\widehat P_1(c)$ is the sum of Eq.~(\ref{eq:reweight}) over the
mixtures of group $c$. Since $P_1(c)\ge\theta$ for all groups, $D_\theta(n)$
cannot exceed $\log_2(1/\theta)$, the value for a run that places all its
weight on mixtures of total probability $\theta$. Errors of several
bits thus mean that a run placed most of its weight on improbable mixtures. The threshold $\theta=10^{-3}$ gives each group
at least ten visits on average in $10^4$ sweeps at $\beta=1$. In V1--V3, ideal
p-bits at $\beta=0.2$ have relative efficiencies with $D_\theta$ that are up to a
fifth smaller than with $D$. In the random tasks
of Fig.~\ref{fig:scaling}, $D$ gives similar or larger median relative
efficiencies than $D_\theta$, about three times larger with 16 chemicals, and
nearly the same error at $\beta^\ast$.

Since the groups partition the mixtures, Eqs.~(\ref{eq:trace}) and
(\ref{eq:asyvar}) hold for them with $s$ replaced by $c$ and define
$A_\theta(\beta)$. Eq.~(\ref{eq:closed}) then gives
$\lim_{n\to\infty}n\var\widehat P_1(c)$ with $h_s$ replaced by
$h_c(r)=w(r)[\delta_{c(r)c}-P_1(c)]$, which also has zero mean under
$P_\beta$, and $A_\theta(\beta)$ is the sum of these limits divided by
$P_1(c)$. Without correlations between sweeps, the steps that lead to
Eq.~(\ref{eq:Atilde}) give
\begin{equation}
\tilde A_\theta(\beta)=\sum_r\frac{P_1(r)^2}{P_\beta(r)}\Big[\frac{1}{P_1(c(r))}-1\Big],
\label{eq:Atildetheta}
\end{equation}
where $c(r)$ is the group of mixture $r$. Eq.~(\ref{eq:Atildetheta})
reduces to Eq.~(\ref{eq:Atilde}) when all groups are single mixtures,
and at $\beta=1$ it equals the number of groups minus one. The
matrix $\mathcal Z$ has $2^{32}$ elements for 16 p-bits, but
$\mathcal Zh_c=\sum_{t\ge0}T^th_c$ is summed by applying one sweep after
another to $h_c$, each sweep consisting of the $N$ single-p-bit updates of
Eq.~(\ref{eq:conditional}). We stop
the series when an increment falls below $10^{-10}$ times the norm of $h_c$.
If this takes more than 2000 sweeps, which happens when the relaxation
time of the chain exceeds about 90 sweeps, we regard the correlations of
the chain as too long for the second-order theory and do
not apply it at that temperature. On the development tasks, wherever the
series converged, the average error of the runs divided by the
prediction had a median within 5\,\% of one for all $\theta$ from
$10^{-2}$ to $10^{-10}$. Where it did not converge, the median ratio at
$\theta=10^{-3}$ was 6.5. In the random tasks of Fig.~\ref{fig:scaling}d this
ratio exceeded 1.2 only with 16 chemicals at the highest temperatures. The sampling
temperature $\beta^\ast$ of a task is the one with the smallest $A_\theta$
among the temperatures at which the theory applies.

\subsection*{Energy barriers and mixing}

We measure energies in units of the target temperature, so that
$E(s)=-\ln P_1(s)$ up to a constant. Two mixtures are neighbors if they
differ in the state of one p-bit, and a mixture $r$ is a local minimum if
all its neighbors have higher energies. The height of a path of neighboring
mixtures is the largest energy along it. Let $H(r)$ be the smallest height
of the paths from $r$ to the most probable mixture $s_{\mathrm{MAP}}$. The
energy barrier of a task is
\begin{equation}
\Delta E=\max_{r\ne s_{\mathrm{MAP}}}\,[H(r)-E(r)],
\label{eq:barrier}
\end{equation}
where the maximum runs over all local minima other than $s_{\mathrm{MAP}}$, including
those of small posterior probability. When $s_{\mathrm{MAP}}$ is unique,
$\Delta E$ equals the depth of the deepest local minimum that is not a global
minimum. This depth sets the cooling
schedules of simulated annealing\cite{r:hajek88} and the mixing time at low
temperature\cite{r:nardi16}. In V2, where C and A+B are equally probable,
$\Delta E$ is the height of the lowest saddle between them above their common
energy. We compute
$H$ for all $2^N$ mixtures with Dijkstra's shortest-path algorithm, in which
the length of a path is replaced by its height. Reaching $s_{\mathrm{MAP}}$ from $r$
requires passing a mixture whose energy exceeds $E(r)$ by $H(r)-E(r)$. At
inverse temperature $\beta$ this takes of the order of
$\exp\{\beta[H(r)-E(r)]\}$ sweeps to leading exponential
order\cite{r:nardi16,r:ingrassia94}. We
therefore compare $\beta\Delta E$ with $\ln n$. The comparison contains no fitted parameter. The criterion
of the theory allows relaxation times up to about 90 sweeps. The change
from fast to slow mixing is then expected close to $\Delta E=\ln90\approx4.5$,
and it lies between 4.1 and 5.0. Judged by the error after $10^4$ sweeps, it is
expected close to $\ln10^4=9.2$, and in Fig.~\ref{fig:scaling}e it lies between
$\Delta E=5$ and $\ln10^6\approx13.8$.

\subsection*{Use of a large language model}

Claude (Anthropic) was used to verify and write code for the simulations, the data analysis and the figures, under
the direction of the authors, who checked all output and take full responsibility for the content.

\subsection*{Data availability}

The records of all hardware runs presented here, the results of the simulations and the data behind every figure
will be deposited in Zenodo on publication.

\subsection*{Code availability}

The code used to compute the posteriors and the theory, to simulate ideal p-bits without and with calibration and to analyze the
runs will be deposited in Zenodo together with the data. The controller code is that of
Ref.~\onlinecite{r:wanfou26}.

\linespread{0.97}
\bibliography{references}

\section*{Acknowledgements}

This work was supported by the Gregg-Graniteville Foundation and the Ministry of
Education, Youth and Sports of the Czech Republic (MEYS, project
Inter-Excellence No.~LUAUS26281).

\section*{Author contributions}

Y.B. synthesized the polymer. T.W. fabricated the devices, built the probabilistic computers, wrote their control
code and operated them. L.K. developed the theory and inference tasks and analyzed the runs. S.H.F. conceived the
polymer p-bits and directed the construction and testing of the computers. All authors wrote the manuscript.

\section*{Competing interests}

S.H.F., T.W. and Y.B. are inventors on a provisional patent application related to this work, filed by the Clemson
University Research Foundation. The authors declare no other competing interests.

\section*{Correspondence}

Correspondence and requests for materials should be addressed to L.K. or S.H.F.

\setcounter{figure}{0}
\renewcommand{\figurename}{Extended Data Fig.}
\renewcommand{\thefigure}{\arabic{figure}}
\renewcommand{\theHfigure}{ED\arabic{figure}}

\begin{figure*}
\makebox[\textwidth][c]{\includegraphics{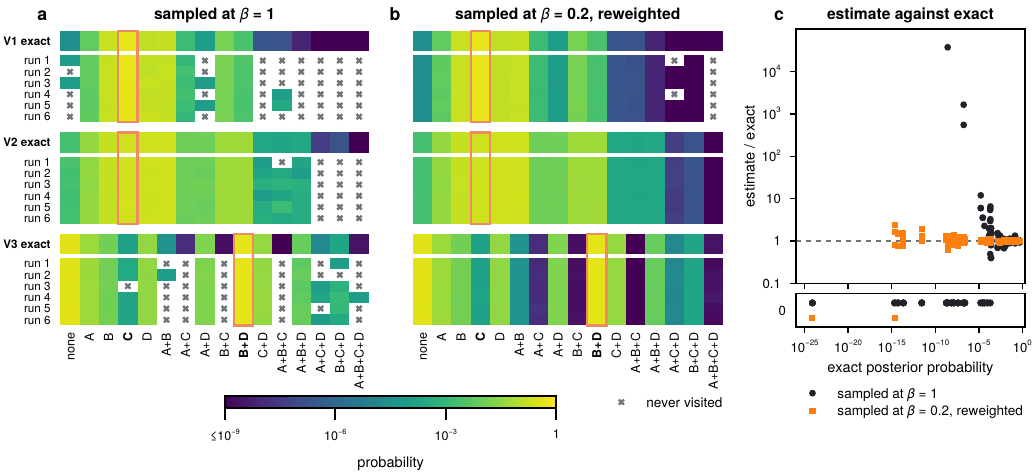}}
\caption{\textbf{Estimates of the whole posterior at $\beta=1$ and $\beta=0.2$.}
\textbf{a}, Estimated probability of each of the 16 mixtures (columns)
after 10\,000 sweeps in the six hardware runs of each task at $\beta=1$.
The top row of each task gives the exact posterior. The mixture present is
framed, and crosses mark mixtures that a run never visited. Probabilities
below $10^{-9}$ share the darkest color.
\textbf{b}, The same for the six runs at $\beta=0.2$ after reweighting
with Eq.~(\ref{eq:reweight}).
\textbf{c}, Ratio of each estimate in \textbf{a} (dark) and \textbf{b}
(orange) to the exact probability. Mixtures never visited are shown at 0. In
\textbf{a}, each of the few visits to the least probable mixtures followed an
update in which P3 took state 1 at a large negative input, with a
probability far above that of an ideal p-bit. This error has little effect on the
estimates in \textbf{b}, since at $\beta=0.2$ these mixtures are
visited often.}
\label{fig:maps}
\end{figure*}

\begin{figure*}
\makebox[\textwidth][c]{\includegraphics{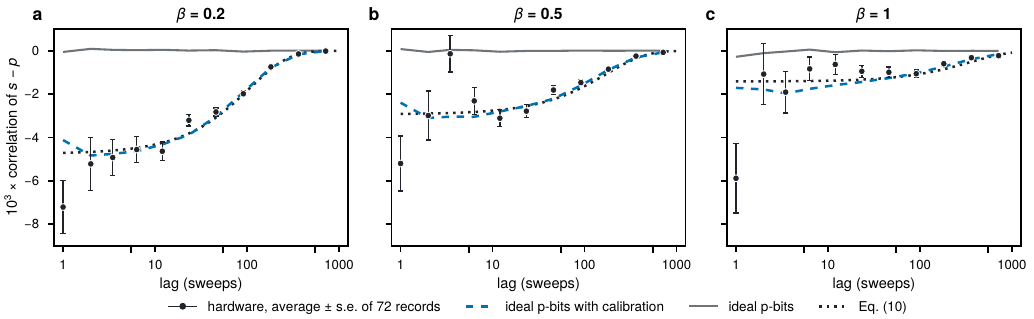}}
\caption{\textbf{Correlation of successive deviations of p-bits with calibration at
each lag.} Covariance of $s_i-p$, the state of a p-bit minus the probability
of state 1 that the controller sets, between updates separated by a given number of sweeps, divided by the average of
$p(1-p)$, at $\beta=0.2$ (\textbf{a}), 0.5 (\textbf{b}) and 1 (\textbf{c}),
pooled over the four p-bits and the three tasks and averaged over lag bins
of doubling width. Dots give the hardware, the average and standard error over
its 72 records, each of one p-bit in one run. Dashed lines give ideal p-bits
with calibration and gray lines ideal p-bits, each
from 1000 simulated runs of each task. Dotted lines give
Eq.~(\ref{eq:rescorr}) with the average of $p(1-p)$ over the recorded updates.}
\label{fig:rescorr}
\end{figure*}

\clearpage
\section*{Supplementary Note 1: Optimal sampling temperature for independent samples}
\setcounter{equation}{0}

\renewcommand{\theequation}{S\arabic{equation}}
\renewcommand{\theHequation}{S\arabic{equation}}

This note derives the properties of $\tilde A(\beta)$ stated in the text.

\emph{Minimum below $\beta=1/2$.} With $P_\beta(r)=e^{-\beta E(r)}/Z(\beta)$, Eq.~(\ref{eq:Atilde}) becomes
\begin{equation}
\tilde A(\beta)=\frac{Z(\beta)\,Z(1-\beta)}{Z(1)}-\frac{Z(\beta)\,Z(2-\beta)}{Z(1)^2}.
\label{eq:Atildeclosed}
\end{equation}
The logarithms of $Z(\beta)Z(1-\beta)$ and $Z(\beta)Z(2-\beta)$ are
symmetric about $\beta=1/2$ and $\beta=1$, respectively, and convex, since
the second derivative of $\ln Z$ is the variance of $E$ under $P_\beta$. The
first is therefore smallest at $\beta=1/2$, and the second decreases up to
$\beta=1$. Hence $\tilde A$ increases on $1/2\le\beta\le1$. Since the logarithm of
$1/P_\beta(r)=Z(\beta)e^{\beta E(r)}$ is convex as well, every term of
Eq.~(\ref{eq:Atilde}) is convex, and so is $\tilde A$. It therefore increases
for all $\beta\ge1/2$, and its minimum lies below $\beta=1/2$.

\emph{Comparison of $\beta=0$ with $\beta=1/2$.} We write $g_r=P_1(r)^{1/2}$, so that
$\sum_rg_r^2=1$, and $\bar g=2^{-N}\sum_rg_r$. Eq.~(\ref{eq:Atilde}) gives
\begin{equation}
\tilde A(0)=2^N\sum_rg_r(g_r-g_r^3),\qquad
\tilde A(1/2)=2^N\bar g\sum_r(g_r-g_r^3)\le\Big(\sum_rg_r\Big)^2,
\label{eq:Atildeends}
\end{equation}
and hence
\begin{equation}
\tilde A(0)-\tilde A(1/2)=2^N\sum_r(g_r-\bar g)(g_r-g_r^3)
=2^N\sum_r(g_r-\bar g)^2\,(1-g_r^2-g_r\bar g-\bar g^2),
\label{eq:A0Ahalf}
\end{equation}
where the second form uses $\sum_r(g_r-\bar g)=0$ and
$g_r^3-\bar g^3=(g_r-\bar g)(g_r^2+g_r\bar g+\bar g^2)$. If the posterior is
not uniform, $\bar g^2<2^{-N}$ by the Cauchy--Schwarz inequality. With
$g_r^2\le\max_rP_1(r)$ and $g_r\le1$, every factor
$1-g_r^2-g_r\bar g-\bar g^2$ in Eq.~(\ref{eq:A0Ahalf}) is then positive if
$\max_rP_1(r)\le1-2^{-N/2}-2^{-N}$, and $\tilde A(0)>\tilde A(1/2)$. A
necessary condition for $\tilde A(0)<\tilde A(1/2)$ is therefore
$\max_rP_1(r)>1-2^{-N/2}-2^{-N}$. This value is 0.69 for $N=4$ and
approaches one as $N$ grows. Such posteriors therefore become very unlikely.

\end{document}